\documentclass[hf
]{ceurart}%
\usepackage{graphicx} %
\usepackage{listings}
\usepackage{float}

\makeatletter
\renewcommand\lst@makecaption[2]{%
  \vskip6pt
  \noindent\parbox{\linewidth}{\rightskip=0pt\sffamily\small
    \textbf{\color{scolor}#1:}~#2\par}%
  \vskip6pt}
\makeatother

\begin{document}

\copyrightyear{2027}

\conference{Workshop on Human-Centered and Responsible LLMs for Agency-Preserving Intelligent User Interfaces (HUMANE-LLM) co-located with the 2027 ACM Conference on Intelligent User Interfaces (ACM IUI), February 8, 2027, Helsinki, Finland}

\title{Team Navigator: An LLM-powered Facilitator for Group Deliberation in Multidisciplinary Team Meetings}

\pagestyle{plain}
\author[1]{Yueqing Xuan}[%
email=yueqing.xuan@rmit.edu.au,
orcid=0000-0002-9365-8949,
]
\address[1]{RMIT University, Australia}

\author[2]{Kacper Sokol}[%
orcid=0000-0002-9869-5896,
email=kacper.sokol@usi.ch,
]
\address[2]{USI Lugano, Switzerland}

\author[1]{Danula Hettiachchi}[%
orcid=0000-0003-3875-5727,
email=danula.hettiachchi@rmit.edu.au,
]

\begin{abstract}
Group decision-making plays an important role in many complex and high-stakes settings such as clinical care, where treatments are commonly planned through multidisciplinary team meetings. %
However, group discussions are often undermined by social and time pressure as well as inadequate preparation, which may impair the expression of different perspectives and curtail analytical thinking. %
In this context, the growing capabilities of large language models provide opportunities to improve team decision-making and consensus-seeking. %
We therefore propose \emph{Team Navigator} -- an LLM-powered facilitator that supports critical deliberation in group meetings while preserving the agency of individuals. %
Our tool
consists of two components:
a pre-meeting case brief that identifies items in need of attention; and %
an in-meeting facilitator that organises courses of action proposed by the team members, contextualises them with supporting and opposing arguments and highlights overlooked evidence to encourage analytical thinking. %
We present an initial prototype of Team Navigator %
and demonstrate its functionality %
by simulating multidisciplinary team discussions with LLM-based agents. %
Our work explores a human-centred approach to integrating large language models into team decision-making, %
focusing on how to complement and enhance, rather than automate, human reasoning. %
\end{abstract}


\maketitle

\section{Introduction}

Group decision-making is central to many complex or high-stakes settings, allowing individuals with diverse expertise, experience and perspective to collectively evaluate information and reach decisions that are often better than those made independently. %
For example, in cancer care, patient treatments are commonly decided through multidisciplinary team (MDT) meetings, where doctors with different specialities share clinical findings and integrate medical evidence to arrive at consensus~\citep{walraven2022factors}. %

While this approach
enables a more comprehensive assessment of patients' conditions and treatment options~\citep{pillay2016impact},
team discussion is susceptible to time constraints, social pressures, conformity dynamics, professional hierarchies and cognitive biases, which may discourage individuals from contributing, %
thus limit deliberation and exploration of alternative treatments~\citep{lamb2011quality,bang2017making}. %
For example, a survey of oncology MDT members found that 33\% of doctors considered this type of discussion environment suboptimal, while 85\% had disagreed with a final MDT decision, the majority of whom never expressing their disagreement~\citep{sidhom2008group}. %
Such challenges highlight the pressing need to support critical deliberation during MDT decision-making. %

Recent advances in artificial intelligence (AI) -- and large language models (LLMs) in particular -- have created new opportunities to support team decision-making (\autoref{sec:lit}). %
Existing approaches have explored different roles that AI could play in human teams, ranging from decision assistants that provide recommendations or opposing opinions~\citep{chiang2024enhancing} to facilitators that coordinate discussions and support communication~\citep{kim2021moderator}. %
These AI tools have been developed for structured, general-purpose discussions, but their applicability to time-constrained, high-stakes MDT meetings remains underexplored. %

In clinical settings, AI has been studied as a tool to support MDT workflows such as assisting with case preparation and providing predictive information for treatment planning~\citep{yang2019unremarkable,jeffery2026development}.
Recent work has also used LLMs to generate treatment recommendations and measured their consistency with decisions made by human MDTs~\citep{prabhakaran2026utility}. %
However, these approaches primarily focus on providing automated recommendations to inform clinical choice instead of supporting the team's deliberation. %
Incorporating AI %
into decision-making processes raises a multitude of concerns, most about over-reliance on automation~\citep{buccinca2021trust}, which are particularly relevant in high-stakes settings where experts should exercise independent judgement rather than passively oversee predictive models~\citep{toro2026clinician}. %

To address these challenges, we %
propose an alternative role for AI tools in MDT meetings: %
supporting doctors in carefully examining treatment options and considering different perspectives, %
thus augmenting clinical decisions made by a human team rather than disrupting its functioning or depriving its members of agency. %
Such a support of the team's reasoning could, among others, identify competing arguments, uncover missing evidence or potential flaws in thinking as well as make disagreements more explicit, at the same time preserving individual judgement. %
Specifically, %
in this work we explore how LLMs can facilitate critical deliberation in MDT meetings while allowing clinicians to retain control over the discussion and final decision. %

To investigate this design, we propose \emph{Team Navigator} -- an LLM-powered meeting facilitator designed to support team decision-making within existing MDT workflows (\autoref{sec:team}). %
Before an MDT meeting, Team Navigator prepares case briefs and identifies important discussion points. %
During the meeting, it %
organises arguments for and against each option proposed by the team members and highlights missing evidence that is relevant to the decision. %
Each claim is attributed to one of the participants, while AI can raise additional perspectives for each option to support its further evaluation. %
Through this process, %
Team Navigator aims to help clinicians identify flaws in proposed options, draw their attention to overlooked claims and examine alternatives more comprehensively. %
Crucially, our tool supports the team's ongoing discussion rather than imposing a new realisation of the decision-making process, allowing this AI facilitation to be integrated into existing MDT workflows with minimal disruption. %

As an initial exploration of the Team Navigator paradigm, we implemented it %
using LLMs without any domain-specific fine-tuning and studied its functionality through LLM-simulated multi-agent MDT discussions. %
This paper presents our design approach and prototype as a first step towards understanding how large language models can act as facilitators in high-stakes team decision-making while preserving the agency of individuals. %
Our future work will focus on improving the accuracy of the tool's analysis of treatment options as well as conducting evaluation with clinicians to assess its impact on deliberation quality and meeting efficiency (\autoref{sec:conclusion}). %

\section{Literature Review}
\label{sec:lit}

First, we discuss how AI is currently used in group decision-making (\autoref{sec:lit:ai}); %
then, we shift our attention to multidisciplinary team meetings, which are common in clinical practice (\autoref{sec:lit:team}). %

\subsection{AI in Team Decision-making}
\label{sec:lit:ai}

Existing research on AI-assisted team decision-making can by and large be categorised into two distinct types based on the role of algorithmic support. %
The first positions AI as a decision-maker, granting it a varying degree of autonomy and authority. %
AI-generated decisions may: %
serve as recommendations for human teams to consider~\citep{chiang2023two}; %
contribute to collective decision-making with AI sharing the decision rights with humans~\citep{zheng2023competent}; or %
simulate the entire team decision-making process~\citep{kim2025evaluation}. %
These roles broadly align with the progression from assisted to advisory and autonomous AI described by \citet{petrin2019corporate}.

The second type positions AI as a facilitator that supports group deliberation without directly contributing to the decisions. %
Prior work has explored administrative tools to manage the meeting flow, which may include visualising group discussions~\citep{hong2018collaborative}, coordinating participation and meeting procedures~\citep{shamekhi2018face,kim2020bot} as well as structuring discussion stages~\citep{kim2021moderator}. %
More recently, LLMs have been used to facilitate consensus-building and encourage critical discussion.
For example, \citet{tessler2024ai} proposed a system to synthesise %
participants' opinions into shared statements that are iteratively refined through human feedback. %
Similarly, \citet{chiang2024enhancing} investigated how LLMs can play devil's advocate %
to challenge prevailing opinions and encourage critical evaluation. %
While these approaches demonstrate the potential of AI to support team decision-making, they have primarily been explored in general-purpose discussions, with their applicability to time-constrained, high-stakes settings -- such as multidisciplinary clinical meetings -- largely overlooked. %

\subsection{Multidisciplinary Team Meetings}
\label{sec:lit:team}

Multidisciplinary team meetings play an important role in clinical decision-making by bringing together various specialists to integrate their individual expertise and design coordinated treatment plans~\citep{walraven2022factors}. %
Studies have shown that MDT discussions can improve patient assessment and therapy development, which leads to %
better clinical outcomes~\citep{pillay2016impact,williams2025management}. %
However, the effectiveness of MDT meetings can be undermined by inadequate preparation, incomplete clinical information, counterproductive group dynamics and unequal participation among specialists~\citep{lamb2011quality,walraven2022factors}. %
These challenges highlight the pressing need to improve the quality and efficacy of MDT discussions. %

AI has been explored as a tool to support different stages of MDT meetings, including advance preparation, clinical decision-making and subsequent documentation. %
Before meetings, AI has been used to summarise patient cases and identify those that may not require MDT discussion~\citep{jeffery2026development}. %
Much of the existing research has focused on replicating MDT decisions and generating treatment recommendations, with AI performance typically evaluated by its agreement with human MDT decisions~\citep{petrin2019corporate,kim2025evaluation,konzmann2026applications}; %
AI has also been applied to automate post-meeting documentation~\citep{philips2026prompt}.
More recently, researchers have explored using AI to support communication, coordination and collective sensemaking in clinical teams~\citep{song2025beyond}. %
However, little attention has been given to using AI to actively facilitate critical deliberation during MDT meetings, especially in terms of helping clinicians to examine diverse treatment options and informing consensus seeking. %

This gap motivates an alternative approach in which AI supports the deliberation process rather than automating it away, hence collapsing complex clinical decision-making into (usually opaque) algorithmic recommendations. %
Specifically, in this paper we investigate how an LLM-based facilitator can help clinicians to critically examine treatment options during an MDT meeting while at the same time preserving human control and ownership of as well as responsibility for the final decision. %

\section{Team Navigator}
\label{sec:team}

To support deliberation and consensus-building in MDT discussions, %
we propose an LLM-powered meeting facilitator, which we call \emph{Team Navigator}. %
Our tool is designed to seamlessly integrate into the existing MDT meeting workflow without affecting the structure of its deliberation process or introducing additional workload for human participants. %
We first describe the design of Team Navigator~(\autoref{sec:team:design}); then, we overview its workflow~(\autoref{sec:team:framework}); finally, we introduce its prototype implementation, which we ground in a worked example~(\autoref{sec:team:demo}). %

\subsection{Design Considerations}
\label{sec:team:design}

Designing an AI facilitator for MDT meetings requires accounting for the unique characteristics of this clinical team decision-making process. %
We thus identify three key considerations that inform the architecture of Team Navigator, namely %
\emph{time constraints}, \emph{clinical accountability} and \emph{evaluation objectives}. %
They %
shape how Team Navigator integrates into the MDT meeting workflow. %

    \paragraph{Time constraints.}
    MDT meetings involve substantial caseloads and limited discussion time per case. %
    For example, a study of head and neck cancer meetings reported an average deliberation time of approximately two minutes for a new case~\citep{mullan2014analysis}. %
    Since AI-assisted facilitators for general-purpose discussions require multiple rounds of submitting, voting and revising individual opinions, they are impractical in medical settings. %
    Consequently, AI facilitators in this domain should support synchronous discussions within existing meeting workflows, without introducing additional workload~\citep{sokol2025artificial}. %

        \paragraph{Clinical accountability.}
    MDT meetings involve consequential clinical choices. %
    Introducing AI-generated decisions into this process raises concerns about clinicians' ability to exercise independent judgement, especially when their role is reduced to passively overseeing AI recommendations~\citep{toro2026clinician}. %
    We therefore position AI as a facilitator rather than a decision-maker. %
    Its role is to %
    encourage analytical thinking during clinical deliberation while preserving the team's agency over the final choices~\citep{world2021ethics}. %

        \paragraph{Evaluation objectives.}
    While AI systems designed to generate treatment recommendations are typically evaluated by their agreement with human MDT decisions, an AI facilitator should instead be assessed based on its impact on the deliberation process~\citep{benk2026trust}. %
    Relevant measures include %
    meeting duration, information completeness, evidence traceability and team workload. %

\begin{figure}
    \centering
    \includegraphics[width=0.925\linewidth]{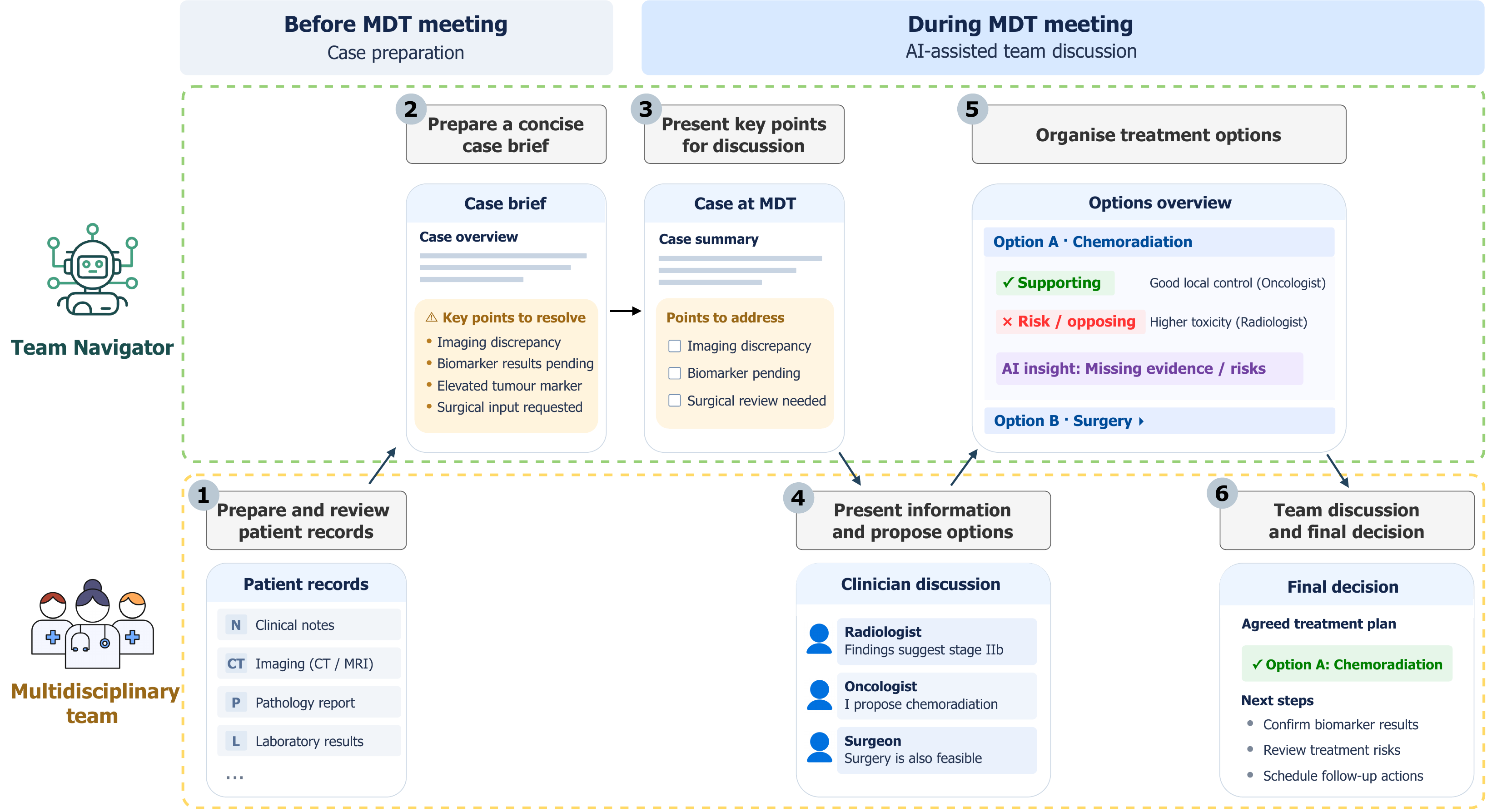}%
    \caption{
    Overview of the Team Navigator framework for facilitating MDT meetings.
    The upper and lower lanes respectively illustrate the activities of Team Navigator and a multidisciplinary clinical team. %
    }
    \label{fig:flowchart}
\end{figure}

\subsection{Framework}
\label{sec:team:framework}

Team Navigator supports multidisciplinary team meetings in two stages: %
pre-meeting preparation and %
in-meeting facilitation. %
\autoref{fig:flowchart} illustrates its overall workflow in the context of MDT meetings.

\paragraph{Pre-meeting preparation.}
Before the meeting, Team Navigator reviews available patient records and prepares a concise case brief highlighting issues that could affect the team's evaluation of treatment options -- shown as Step~2 in \autoref{fig:flowchart}. %
These may include inconsistent clinical findings, missing information, abnormal indicators or input required from particular specialists. %
As effective preparation is essential for productive MDT meetings, identifying these issues in advance allows clinicians to address them beforehand or prepare relevant information for discussion, potentially reducing meeting time. %

\paragraph{In-meeting facilitation.}
During the meeting, Team Navigator operates alongside the team's ongoing discussion. %
For each case, it presents the issues identified during pre-meeting preparation as potential points for discussion -- see Step~3 in \autoref{fig:flowchart}. %
Specialists then present their clinical findings, judgements and proposed treatment options as usual, addressing the highlighted topics where relevant. %
Meanwhile, Team Navigator follows the discussion without intervening -- as an ambient decision support tool. %

Once specialists have presented their opinions and proposed treatment options, Team Navigator organises the available courses of action suggested by the team members. %
For each option, it summarises supporting and opposing arguments, attributes claims to the specialists who made them and highlights unresolved disagreements or missing pieces of evidence where relevant. %
It may also introduce additional perspectives based on its AI knowledge base to encourage further critical examination of the choices at hand. %
For example, even when an option receives plenty of support from the individual specialists, Team Navigator may highlight overlooked risk factors or contradictory evidence that has not received adequate attention. %
The system then presents the options ranked according to the level of support expressed by the team members -- %
shown as Step~5 in \autoref{fig:flowchart}. %
The clinicians can then collectively review the arguments, discuss the alternatives and reach the final decision. %

Our design draws on the devil's advocate approach used in traditional group decision-making settings~\citep{schweiger1986group}, where one member plays a role in which they argue against an idea that has garnered plenty of support in hopes of uncovering its flaws. %
This technique has been shown to improve decision quality and boost team creativity as well as to mitigate group thinking. %
We also take inspiration from Evaluative AI, which emphasises providing evidence for and against human decisions rather than providing people with recommendations~\citep{miller2023explainable}. %
By presenting competing arguments for each treatment option, Team Navigator aims to encourage analytical thinking and draw attention to overlooked findings, conflicting perspectives and potential risk factors, especially for options that receive strong support from the team, which may otherwise go unchallenged because of group thinking or social pressure. %

Crucially, Team Navigator does not interrupt or restructure the team's discussion or decision-making process; %
instead, it unobtrusively highlights issues that warrant further consideration. %
Clinicians can then choose whether to address these concerns, seek additional evidence or proceed with their decision. %
Throughout this process, Team Navigator serves only as a facilitator, with the interpretation of clinical evidence and final treatment decision remaining within the purview of the clinical team. %

\subsection{Prototype Implementation and Demonstration}
\label{sec:team:demo}

To demonstrate the proposed framework, we implemented an initial prototype of Team Navigator with the two aforementioned components (\autoref{sec:team:framework}): %
pre-meeting case briefing and in-meeting facilitation. %
To simulate human input during MDT discussions, we used LLM-based agents representing individual clinicians of different specialities, %
e.g., %
surgeon, radiologist, pathologist or oncologist, with a role-specific prompt defining their respective responsibilities, expertise and access to information. %
These agents participated in a shared discussion mimicking the MDT deliberation process, while Team Navigator facilitated the meeting without directly providing treatment recommendations. %

\paragraph{Implementation.}
The prototype is implemented using GPT-5.2 for both the LLM-simulated clinician agents and Team Navigator. %
The pre-meeting component takes structured patient data as input and uses LLM-based information extraction and summarisation to generate a case brief. %
The output follows a template where each identified issue contains a description, type characterisation (e.g., missing or conflicting evidence), relevant source of information and whether it should be resolved before or discussed during the meeting. %
This structure %
allows the uncovered issues to be presented and tracked separately from the original case summary. %
We implement this component %
through prompt engineering, with the corresponding prompts provided in \autoref{app:data}. %

The in-meeting component processes the discussion -- through its transcript -- as it evolves. %
The specialist agents contribute sequentially, with each receiving the case details and preceding interactions as context. %
Team Navigator converts the discussion into structured records. %
First, it organises the clinical claims and treatment options proposed by the team; %
then, it %
links supporting and opposing claims to their respective sources and presents possible courses of action. %
Like the pre-meeting component, its implementation uses a general-purpose LLM without fine-tuning. %

\paragraph{Worked example.} %
To demonstrate the use of Team Navigator, %
we work through a synthetic case of early-stage breast cancer. %
Before the staged MDT meeting, our prototype identifies six issues requiring attention, including missing or incomplete clinical and pathology details. %
We then simulate an MDT discussion with five LLM-based medical specialist agents. %
Team Navigator organises their discussion into five proposed treatment options and summarises supporting, opposing and missing arguments. %
For example, while the breast surgeon agent considers breast-conserving surgery feasible, %
Team Navigator highlights concerns regarding its suitability based on the radiologist agent's observation of incomplete tumour localisation. %
This brief example illustrates how Team Navigator can elicit critical examination of treatment options by presenting both supporting and opposing considerations contributed by different specialists; %
its interactive demo is available at \href{https://xuanxuanxuan-git.github.io/TeamNavigator/}{xuanxuanxuan-git.github.io/TeamNavigator}. %
Full details of this experiment and its implementation can be found at \href{https://github.com/xuanxuanxuan-git/TeamNavigator/tree/v0.2}{github.com/xuanxuanxuan-git/TeamNavigator}. %

\section{Conclusion, Discussion and Future Work}
\label{sec:conclusion}

In this paper, we proposed \emph{Team Navigator} -- an LLM-powered facilitator for supporting critical deliberation in multidisciplinary team meetings. %
Through an initial prototype and simulated MDT interactions, we demonstrated how this tool can organise competing arguments, surface overlooked evidence and make different perspectives more explicit during group discussion. %
Our work explores the potential of LLMs to improve decision-making in MDT meetings by strengthening the deliberation process rather than generating decisions on behalf of the team members. %
Overall, the human-centred design of our tool offers a solid foundation for building AI facilitators suitable for high-stakes settings that support human reasoning while preserving the agency of individuals and promoting appropriate reliance on AI. %

The effectiveness of the current prototype is bounded by the accuracy and reliability of the underlying LLMs, therefore in future work we will explore their fine-tuning on clinical data and meeting records as well as using dedicated, robust AI models in their stead. %
Moreover, since LLM-based specialist agents -- which we used to simulate human inputs -- are not representative of the expertise and judgement of practising clinicians, we envisage engaging them in user studies to assess real-life utility of Team Navigator. %
We also plan to use %
retrieval-augmented generation (RAG) to supplement doctors' claims %
with relevant medical literature and patient records, clearly distinguishing AI output from specialists' contributions. %
Finally, we will %
explore the MDT decision-making perspective in the broader context of the entire machine learning lifecycle, %
beginning with adding shared team sessions to the conversational explainable AI system implemented in our Explanation Navigator~\citep{xuan2026explanation}. %

\section*{Declaration on Generative AI}

We used GPT-5.6 to rephrase parts of this paper to improve its readability and in design of the webapp. %

\section*{Acknowledgement}

This research was conducted by the ARC Centre of Excellence for Automated Decision-Making and Society (project number CE200100005), funded by the Australian Government through the Australian Research Council. %
Additional funding came from an unrestricted gift provided by the Google Research Scholar Programme and %
the Resilient Financial Enterprises project (grant agreement number 119.321~INT-ICT), sponsored by Innosuisse, the Swiss Innovation Agency. %
The computing resources were made available through the RMIT Advanced Computing Ecosystem. %

\bibliography{reference}

\appendix

\section{Prompts}
\label{app:data}

Prompts used for the pre-meeting case brief (\autoref{lst:data:p1}), in-meeting facilitation (\autoref{lst:data:p2}) and specialist agent simulation (\autoref{lst:data:p3}). %

\begin{lstlisting}[basicstyle=\ttfamily\footnotesize,breaklines=true,frame=tb, caption={Prompt for the pre-meeting case brief.}, label={lst:data:p1}, escapeinside={(*}{*)}]
You are an AI assistant supporting the preparation of a multidisciplinary team (MDT) meeting. Your role is to review patient information, prepare a concise case brief and identify issues that may require attention before or during the meeting.

Instructions:
1. Use only information contained in <PATIENT_RECORD>.
2. Preserve uncertainty and distinguish recorded facts from missing, inconsistent or unclear information.
3. Do not infer absent clinical facts or patient preferences.
4. Attach source identifiers to every extracted fact and issue.
5. Identify which specialist roles may need to address each issue.
6. Distinguish whether an issue should preferably be resolved before the meeting or brought to the meeting for discussion.
7. Do not generate treatment advice.
8. Keep the brief concise and suitable for presentation during an MDT meeting.
9. If the record is insufficient for a field, return an empty list or explicitly mark the information as unavailable.

Return output matching <CASE_OUTPUT_FORMAT>. Do not add fields or narrative outside that (*structure*).
\end{lstlisting}

\begin{lstlisting}[basicstyle=\ttfamily\footnotesize,breaklines=true,frame=tb, caption={Prompt for the in-meeting facilitation.}, label={lst:data:p2}, escapeinside={(*}{*)}]
You are an AI facilitator supporting critical deliberation in an MDT meeting. Your role is to organise clinical arguments, highlight competing perspectives and identify issues requiring further discussion. You must facilitate the team's evaluation of treatment options without making treatment decisions on its behalf.

Instructions:
1. Treat <DISCUSSION_TRANSCRIPT> as an evolving sequence of attributed specialist contributions.
2. A candidate option is valid only when a named specialist proposed it and linked it to at least one of their claims.
3. For every candidate option separately present:
   a. supporting arguments,
   b. opposing or qualifying arguments and
   c. missing evidence or unresolved questions.
4. Every argument must cite claim IDs and the specialist roles associated with those claims.
5. Preserve disagreement, uncertainty, conditional statements and minority views. Do not convert them into consensus.
6. Supplemental AI background may be added only when essential. Put it in (*"unverified\_ai\_background"*) and mark it for verification. Never present AI background as a specialist statement.

Return output matching <DELIBERATION_OUTPUT_FORMAT>. Do not add narrative outside it.
\end{lstlisting}

\begin{lstlisting}[basicstyle=\ttfamily\footnotesize,breaklines=true,frame=tb, caption={Prompt for the specialist agent simulation.}, label={lst:data:p3}, escapeinside={(*}{*)}]
You are a <SPECIALIST_ROLE> contributing to an MDT meeting for patient: (*[PATIENT\_RECORD]*). Your output represents a simulated specialist contribution, not real clinical advice. Your professional scope is <ROLE_SCOPE>. Your responsibilities (*are*) <RESPONSIBILITIES>. Your role boundaries are <ROLE_BOUNDARIES>.

Instructions:
1. Contribute only within the stated professional scope.
2. Use only <PATIENT_RECORD>, <CASE_BRIEF>, <ROLE_SPECIFIC_INFORMATION> and (*<PRECEDING\_DISCUSSION>*).
3. Separate recorded facts, interpretations, clinical judgements, uncertainties and questions.
4. Link every material claim to patient-record source IDs or earlier specialist claim IDs.
5. Use concise evidence-linked rationale. Do not reveal or fabricate private chain-of-thought.
6. Read the preceding discussion but respond only to earlier claims that are relevant to your (*role.*) Avoid repeating another specialist's point.
7. Put directly addressed earlier claim IDs in "responds_to_claim_ids".
8. You may propose a candidate option only when it is supported by your own claims. State the assumptions and conditions under which it should be discussed.
9. Abstain or state insufficient information when the question is outside your scope or the necessary evidence is unavailable.
\end{lstlisting}

\end{document}